\documentclass[letterpaper,10pt]{article}
\usepackage{opticameet3}
\usepackage[T1]{fontenc}
\usepackage{amsmath,amssymb}
\SetSymbolFont{letters}{bold}{OML}{cmm}{b}{it}
\usepackage{bm}
\usepackage{xcolor}
\usepackage{multicol}
\usepackage{soul}
\usepackage[colorlinks=true,bookmarks=false,linkcolor=black,citecolor=black,urlcolor=black]{hyperref}

\hypersetup{pdftitle={Sparse-Array and Codebook Design for Multi-User Radio-over-Fiber ISAC},pdfauthor={Junchi Liu and Rui Zhang}}

\makeatletter
\renewcommand\normalsize{\@setfontsize\normalsize{10}{10.8}}
\renewcommand\footnotesize{\@setfontsize\footnotesize{8}{9}}
\long\def\@makecaption#1#2{%
  \vskip\abovecaptionskip
  \noindent\parbox{\linewidth}{\normalfont\footnotesize\centering #1. #2\par}\par
  \vskip\belowcaptionskip
}

\renewcommand{\title}[1]{\par{\centering\fontsize{18}{18}\selectfont\bfseries #1\par}}
\renewcommand{\author}[1]{\par{\centering\normalsize\bfseries #1\par}}
\renewcommand{\address}[1]{\par{\centering\footnotesize\itshape #1\par}}
\renewcommand{\email}[1]{\par{\centering\footnotesize\itshape #1\par}}
\renewcommand\section{\@startsection{section}{1}{0pt}%
  {-.1pt}{.1pt}{\normalsize\bfseries}}
\renewenvironment{abstract}
  {\par\noindent\hspace*{.5in}\begin{minipage}{\dimexpr\textwidth-1in\relax}\normalfont\normalsize\textbf{Abstract:\ }}
  {\par\end{minipage}\par}
\makeatother
\DeclareMathAlphabet{\mathcal}{OMS}{cmsy}{m}{n}
\begin{document}
\suppressfloats[t]

\title{ Sparse-Array Multi-User Millimeter-Wave\\Radio-over-Fiber ISAC with Phaseless Angle Estimation}

\author{Junchi Liu, Zijun Wang and Rui Zhang}

\address{Department of Electrical and Computer Engineering, University at Buffalo, Buffalo, New York 14260, USA}

\email{junchili@buffalo.edu, zwang267@buffalo.edu, rzhang45@buffalo.edu.}

\begin{abstract}
We design and demonstrate ambiguity-free sparse-array radio-over-fiber ISAC using codebooks serving two users while sensing two targets.  Fiber--FSO--millimeter-wave experiments show improved communication performance and phaseless angle estimation accuracy despite phase jumps between measurements.

\end{abstract}

\section{Introduction}
Analog radio-over-fiber (A-RoF) enables broadband millimeter-wave (mmWave) access with centralized signal generation and simplified remote units (RUs)~\cite{delmade2021heterodyne}. Integrating wireless sensing into RoF links allows communication and sensing to share the optical fronthaul and radio hardware. RoF integrated sensing and communication (ISAC) has been demonstrated using linear-frequency-modulated signals with horn antennas~\cite{dong2024tfdm}. Orthogonal frequency-division multiplexing (OFDM) has also been used for range and angle estimation with leaky-wave antennas~\cite{steeg2020ofdm} and three-dimensional sensing with phased arrays~\cite{wang2025multimodal}.  
Sparse arrays provide the large aperture needed for fine angular resolution with fewer active elements, reducing RF hardware requirements. However, element spacings greater than half wavelength can introduce angular ambiguities and grating lobes~\cite{tucker2022aliasfree}. In multi-user ISAC, the transmit probing beams must also maintain communication gain toward the users. We further observe phase jumps between successive beam measurements in our fiber--free space optics (FSO)--wireless link, making coherent angle estimation difficult.

 We demonstrate 28-GHz sparse-array A-RoF ISAC over 10-km fiber and a 0.635-m FSO link, serving two users and sensing two targets. OFDM communication reference signals are reused for sensing, with staggered pilots to extend the unambiguous range~\cite{zhang2024staggered}. Jointly designed nonuniform TX/RX sparse arrays further resolve angular ambiguities and suppress beam-sweeping sidelobes. Designed probing codebooks maintain communication gain and enable array-response recovery from power measurements. ESPRIT~\cite{roy1989esprit} then estimates angles from the recovered responses despite phase jumps between beam measurements.
 Experiments show lower BER and angular RMSE than other array and codebook baselines.

\section{Sparse array and phaseless ESPRIT codebook design}
Each phased array contains 64 antenna elements driven by 32 beamforming integrated-circuit (BFIC) channels, with two adjacent elements per channel. We activate $N$ BFIC channels per panel and their selected positions define the TX/RX sparse-array configuration. The RX panel is rotated by $90^\circ$ for complementary spatial sampling. The BFIC channels use 6-bit phase control, with total TX power proportional to $N$. 
\begin{figure}[!b]
\centering
\includegraphics[width=0.97\textwidth]{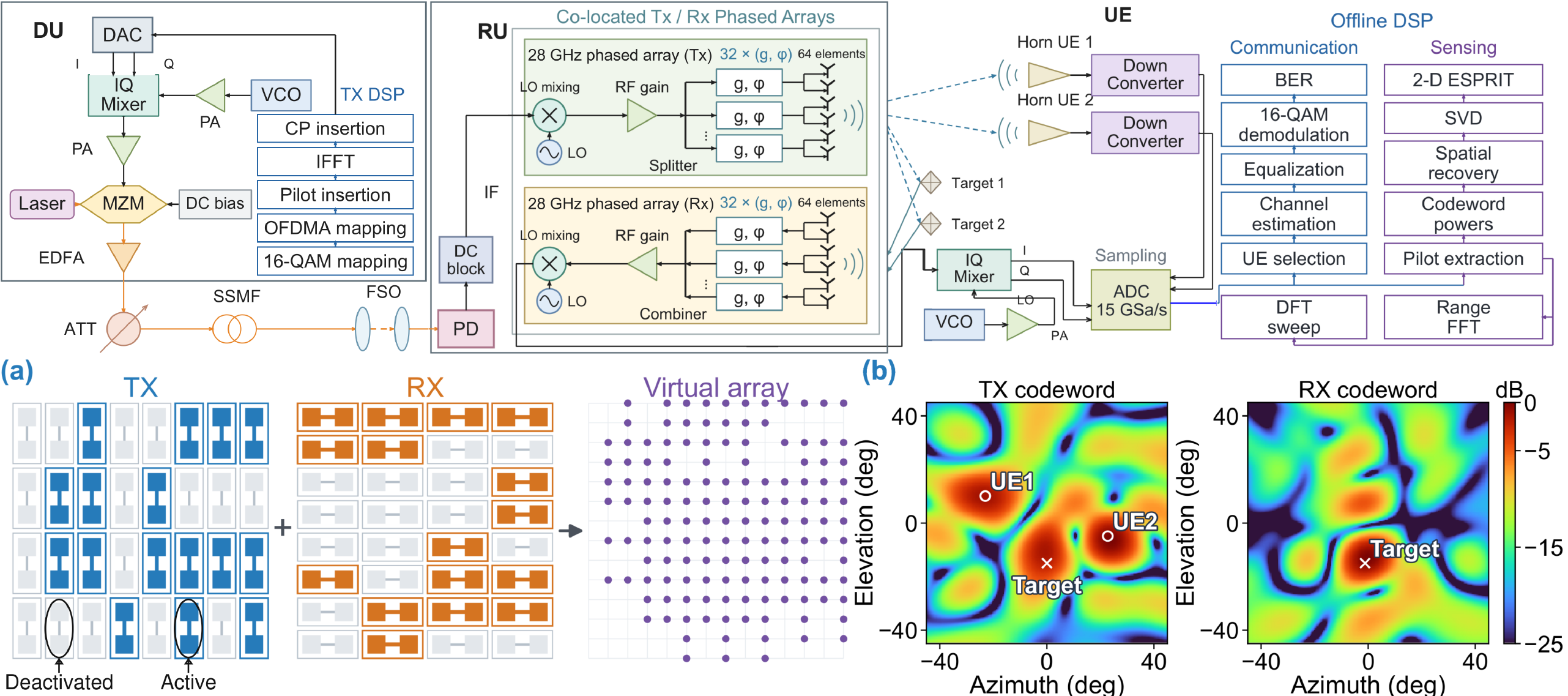}%
\begingroup\setlength{\unitlength}{0.97\textwidth}%
\fontfamily{phv}\fontsize{\dimexpr\unitlength*27/2048\relax}{\dimexpr\unitlength*27/2048\relax}\selectfont%
\linethickness{0.45pt}%
\begin{picture}(0,0)%
\put(-0.7500000,0.0333092){\oval(0.0371094,0.0175781)}%
\put(-0.7500000,0.0147545){\vector(0,1){0.0087891}}%
\put(-0.7500000,0.0045006){\makebox[0pt][c]{Activated}}%
\put(-0.6669922,0.0333092){\oval(0.0371094,0.0175781)}%
\put(-0.6669922,0.0147545){\vector(0,1){0.0087891}}%
\put(-0.6669922,0.0045006){\makebox[0pt][c]{Deactivated}}%
\end{picture}\endgroup

\caption{A-RoF ISAC experimental setup with $N=16$ active BFIC channels per panel. (a) Proposed TX/RX sparse arrays and virtual array. (b) Example TX/RX codeword patterns for two users and a target at $(0^\circ,-15^\circ)$.}
\label{fig:array_beams}
\end{figure}
Figure~\ref{fig:array_beams}(a) shows the $N=16$ TX/RX sparse arrays and the virtual array formed by TX--RX channel pairs.
Stage I obtains coarse user and target directions by sweeping 435 pairs of oversampled discrete Fourier transform (DFT) beams over $\pm30^\circ$ in azimuth and elevation. The OFDM reference signals provide received-power measurements during beam sweeping and range profiles using staggered pilots~\cite{zhang2024staggered}. Offline TX/RX sparse-array design matches full-array scan responses, suppresses TX sweeping sidelobes, and excludes joint angular ambiguities: distinct target directions must not produce identical relative phase patterns at both TX and RX. We first check for joint angular ambiguities. For closely spaced TX/RX panels and far-field targets, we approximate their direction-cosine vectors as $\bm\xi_T\approx\bm\xi_R$, with $\bm\xi=(u,v)^T$, where \(u\) and \(v\) are the direction cosines. For panel $X\in\{T,R\}$, $\mathbf r_{X,p}$ denotes the midpoint of the antenna pair driven by the $p$th active BFIC channel, in $\lambda/2$ units on common transverse axes; $\lambda$ is the wavelength. Each row of $\mathbf D_X$ is the integer coordinate difference $(\mathbf r_{X,p}-\mathbf r_{X,p_X})^T$ relative to a selected reference pair $p_X$. We stack $\mathbf D=[\mathbf D_T^T,\mathbf D_R^T]^T$ and require $\operatorname{rank}(\mathbf D)=2$ and $g_2(\mathbf D)=1$, where $g_2$ is the greatest common divisor of the absolute $2\times2$ determinants formed from pairs of rows of $\mathbf D$. These conditions exclude such angular ambiguities within $u^2+v^2<1$. For each candidate sparse-array configuration, we then compare the normalized TX power response and the normalized product of TX and RX power responses during DFT sweeping with the full-array references on a uniform azimuth--elevation grid. The matching error is the largest absolute difference across both responses, all scan beams, and test directions. Particle swarm optimization and swaps between active and inactive channels reduce this error at fixed $N$. Among up to 256 TX/RX sparse-array configurations with the lowest matching errors found, we select the one with the lowest worst-case TX peak sidelobe level. 
In the experiments, we compare the proposed sparse arrays with the Periodic, grating-lobe-based thinned array (GTA)~\cite{hussain2026gta}, and Complementary~\cite{tucker2022aliasfree} baselines.

Using the selected sparse arrays and Stage-I directions, Stage II refines each sensing target separately while serving both users. Each sweep uses $M_T=4$ TX codewords and includes echoes from both sensing targets, with one path assumed per target ($K=2$).  
For the target being refined, a candidate TX codeword combines quantized steering vectors $\mathbf w_{c,1},\mathbf w_{c,2}$ toward the users and $\mathbf w_s$ toward the target as $\mathbf w=\mathcal Q(\sqrt{(1-\eta)b}\mathbf w_{c,1}+\sqrt{(1-\eta)(1-b)}e^{\mathrm i\phi}\mathbf w_{c,2}+\sqrt\eta e^{\mathrm i\psi}\mathbf w_s)$. Before quantization, $b$ balances the user components and $\eta$ weights the target. We search $b\in[0.3,0.7]$ and $\eta\in[0.1,0.6]$ in steps of 0.1, with relative phases $\phi,\psi\in\{2\pi r/16:r=0,\ldots,15\}$. The operator $\mathcal Q$ quantizes each entry's phase to 6 bits and sets its magnitude to $1/\sqrt N$. 
Each TX codeword must keep each user's gain no more than 2~dB below the unit-norm communication-only reference $\mathbf w_{\rm ref}$ and provide at least 25\% of a unit-norm target-only beam's gain at the target's coarse direction.
For $K$ sensing objects, the selected codewords' complex TX responses at both coarse target directions form a $K\times M_T$ matrix. We greedily select codewords, then replace one at a time to increase this matrix's smallest singular value.
The selected matrix has rank $K$, keeping the two target responses linearly independent for ESPRIT. We next design RX probes for the selected TX codebook. For each TX codeword $\mathbf w_{T,\ell}$, $\ell=1,\ldots,M_T$, we reconstruct the complex RX response $\mathbf h_\ell=\mathbf H\mathbf w_{T,\ell}$ from power measurements ~\cite{rasekh2018noncoherent} using different RX beam probes.
Here $\mathbf H$ is the two-target echo channel after direct-path removal. We treat $\mathbf H$ as fixed over a target's sweep and model the measured phase jumps as an unknown phase offset for each capture. Each unit-norm RX probe must provide at least 50\% of the gain of a unit-norm RX beam steered only toward the current target's coarse direction. We first form $N$ RX probes $\mathbf v_s$ by flipping one channel's phase in the target's Stage-I RX DFT codeword by $180^\circ$ at a time. 
We measure $|x_s|^2$, with $x_s=\mathbf v_s^H\mathbf h_\ell$, and use the largest-power response $x_a$ as the RX phase reference.
For each $s\ne a$, two further power measurements use unit-norm versions of $\mathbf q_{a,s}(z)=[(1+z)\mathbf v_a+(1-z)\mathbf v_s]/2$, with $z\in\{\rho,\mathrm i\}$ and $\rho=10^{-5/20}$ (5-dB attenuation). Multiplying each mixed power by $\|\mathbf q_{a,s}(z)\|_2^2$ corrects for probe normalization.
The individual and mixed powers then determine each response's phase relative to $x_a$. Setting the reference phase to zero and combining these relative phases with the measured amplitudes gives $\widehat{\mathbf x}$. 
The reconstructed RX array response is $\widehat{\mathbf h}_\ell=(\mathbf V_R^H)^{-1}\widehat{\mathbf x}$, where $\mathbf V_R=[\mathbf v_1,\ldots,\mathbf v_N]$. In the noiseless case, $\widehat{\mathbf h}_\ell$ differs from $\mathbf h_\ell$ only by one common phase. The $N$ initial and $2(N-1)$ mixed measurements give $3N-2$ power measurements per TX codeword, or $M_T(3N-2)=184$ per target at $N=16$.
We stack the $M_T$ recovered RX responses as $\widehat{\mathbf Z}=[\widehat{\mathbf h}_1,\ldots,\widehat{\mathbf h}_{M_T}]$. Its $K$ dominant left singular vectors form the RX signal subspace $\mathbf U_R$. The unknown column phases cancel in $\widehat{\mathbf Z}\widehat{\mathbf Z}^H$, so subspace estimation requires no phase alignment between columns. Two-dimensional ESPRIT~\cite{roy1989esprit} estimates and pairs the direction-cosine projections using two RX subarray pairs. For $N=16$, these pairs have translations $(2,0)^T$ and $(0,1)^T$ in $\lambda/2$ units, each with seven matched channel pairs. Their row selectors $\mathbf J_{d,1},\mathbf J_{d,2}$ satisfy $\operatorname{rank}(\mathbf J_{d,1}\mathbf U_R)=K$, $d=1,2$. We choose phase branches nearest the Stage-I directions and associate the refined angles with the target being measured. In the experiments, we compare with quantized pseudorandom (PN) probes~\cite{rasekh2018noncoherent}, coded diffraction pattern (CDP) probes~\cite{candes2015coded}, and codebook learning (CL)~\cite{domae2026dictionary}. All methods use the same sparse arrays, hardware constraints, Stage-I directions, communication and sensing gain requirements, and 184 power measurements per target.

\section{Experiment setup and results}

Figure~\ref{fig:array_beams} presents the experimental setup. A 12-GSa/s dual-output digital-to-analog converter (DAC) generates I/Q components of 16-QAM OFDM with a bandwidth of 1GHz, assigning odd/even subcarriers to Users~1/2. Each frame contains 512 OFDM symbols, with a 12288-point FFT, 1024 active subcarriers (subcarrier spacing $\Delta f=976.5625$~kHz), and a 7.03\% cyclic prefix (CP). Pilots occupy every 32nd subcarrier in every 16th symbol.  An I/Q mixer upconverts the signal to a 5.5-GHz IF, which drives a Mach--Zehnder modulator (MZM) biased at quadrature point for intensity modulation of a 1550-nm laser, with an optical power of 16 dBm. An erbium-doped fiber amplifier (EDFA) boosts optical power from 4.2 to 20.9 dBm. An attenuator (ATT) before the fiber limits launch power to prevent stimulated Brillouin scattering and controls received optical power (ROP).
After transmission over 10-km single-mode fiber and a 0.635-m FSO link (5.1-dB loss), a photodetector (PD) converts the optical signal into an electrical IF signal. The IF signal feeds the 28-GHz TX phased array (TMYTEK BBox $8\times8$ Duo), which integrates an upconverter and power amplifier (PA). 
The co-located RX 28~GHz phased array receives sensing target echoes, and its IF output is downconverted into I/Q components and fed to the ADC sampling at 15~GSa/s. Two single-horn antenna users receive data on interleaved subcarriers through downconverters with 3-GHz IF outputs. DSP includes resampling, LTF frame synchronization, CP removal, FFT, channel estimation and equalization.
Users~1 and~2 are located 1.14 and 2.54~m from the TX, with (azimuth, elevation) angles of $(-15^\circ,10^\circ)$ and $(15^\circ,-5^\circ)$, respectively. Targets~1 and~2 are located 6.13 and 2.30~m from the TX at $(0^\circ,6^\circ)$ and $(28^\circ,-10^\circ)$, respectively.
For each user, BER is the total number of bit errors divided by the total number of bits tested across all probing codewords.
Direct-path referencing removes common fixed optical/electronic delays, with a correction for the TX--RX separation; the reported range is half the total TX--target--RX path length.
The combined 2D angular RMSE is $\sqrt{\mathbb E[(\hat\theta-\theta)^2+(\hat\phi-\phi)^2]}$, where $\theta$ and $\phi$ denote azimuth and elevation in degrees.
Figure~\ref{fig:six_results} presents the communication and sensing results. 
Solid curves represent User~1 in the BER plots and Target~1 in the angular RMSE plots; dashed curves represent User~2 and Target~2.
Each point in Fig \ref{fig:six_results}~(a--e) is based on 10 repeated measurements.

\newcommand{\resultsPanelWidth}{0.2835\textwidth}
\newcommand{\resultsColumnGap}{0.004\textwidth}
\newcommand{\resultsRowGap}{0pt}

\newcommand{\resultLegend}[4]{%
  \put(#1,#2){\begingroup%
    \fontfamily{phv}\fontsize{\dimexpr\linewidth*10/230\relax}{\dimexpr\linewidth*10/230\relax}\selectfont%
    \hypersetup{citecolor=black}\setlength{\fboxsep}{0.15pt}%
    \colorbox{white}{#3~\cite{#4}}%
  \endgroup}}
\newcommand{\resultLegendOverlay}[1]{%
  \begingroup\setlength{\unitlength}{\linewidth}%
  \begin{picture}(0,0)#1\end{picture}%
  \endgroup}

\begin{figure}[!htbp]
\centering

\begin{minipage}[t]{\resultsPanelWidth}
\includegraphics[width=\linewidth,trim=21bp 15bp 1bp 4bp,clip]{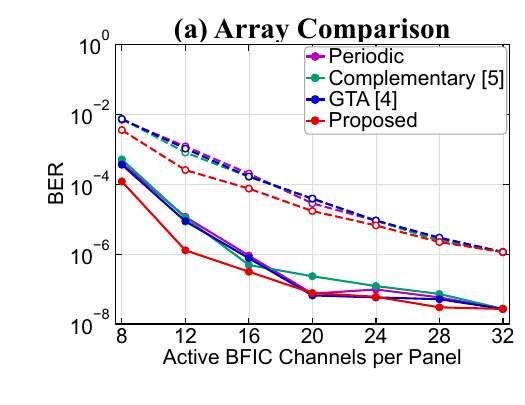}%
\resultLegendOverlay{\resultLegend{-0.4053913}{0.5570587}{GTA}{hussain2026gta}}

\end{minipage}%
\hspace{\resultsColumnGap}%
\begin{minipage}[t]{\resultsPanelWidth}
\includegraphics[width=\linewidth,trim=21bp 15bp 1bp 4bp,clip]{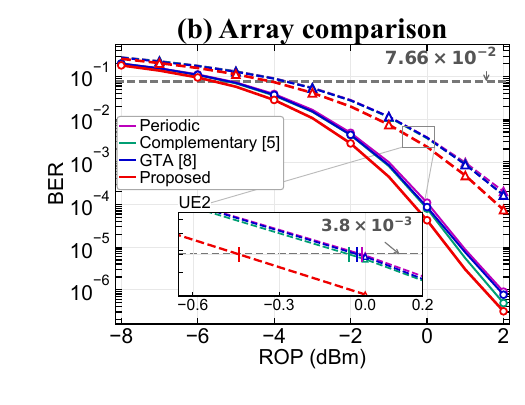}%
\end{minipage}%
\hspace{\resultsColumnGap}%
\begin{minipage}[t]{\resultsPanelWidth}
\includegraphics[width=\linewidth,trim=21bp 15bp 1bp 4bp,clip]{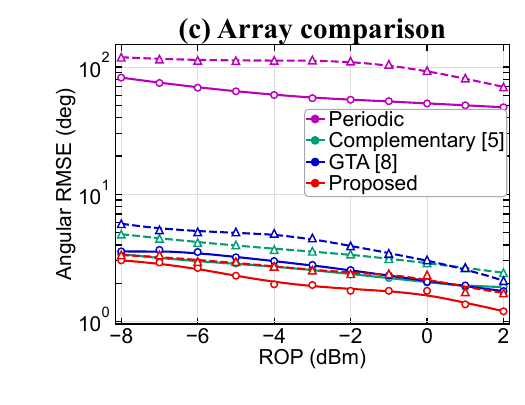}%

\end{minipage}
\par\vspace{\resultsRowGap}
\begin{minipage}[t]{\resultsPanelWidth}
\includegraphics[width=\linewidth,trim=21bp 15bp 1bp 4bp,clip]{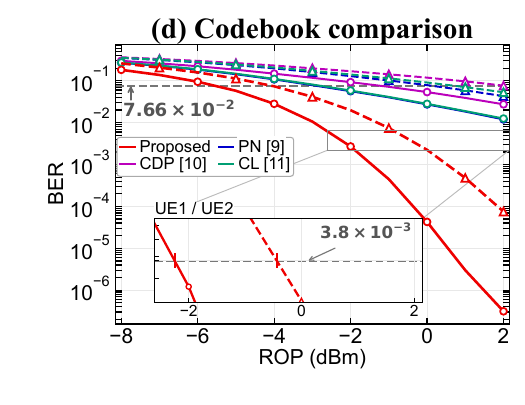}%
\end{minipage}%
\hspace{\resultsColumnGap}%
\begin{minipage}[t]{\resultsPanelWidth}
\includegraphics[width=\linewidth,trim=21bp 15bp 1bp 4bp,clip]{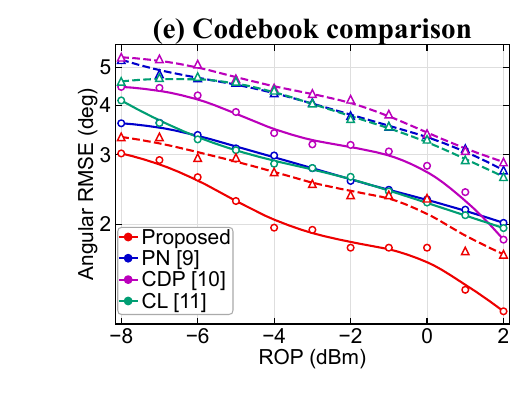}%

\end{minipage}%
\hspace{\resultsColumnGap}%
\begin{minipage}[t]{\resultsPanelWidth}
\includegraphics[width=\linewidth,trim=21bp 15bp 1bp 4bp,clip]{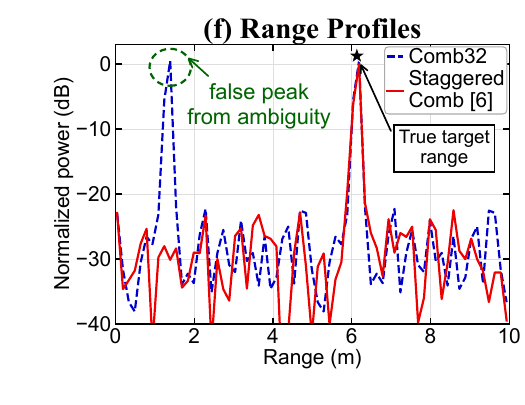}%

\end{minipage}
\caption{Communication and sensing experimental results: (a--c) different sparse arrays with the proposed codebook; (d,e) different codebooks with the proposed sparse array; (f) Range profiles of Comb32 and staggered-comb~\cite{zhang2024staggered} pilots. ROP: $+2$~dBm in (a); $N=16$ per panel in (b--f).}

\label{fig:six_results}
\label{fig:active_ele_results}
\label{fig:sparse_array_results}
\label{fig:codebook_results}
\end{figure}

Figure~\ref{fig:active_ele_results}(a) compares BER as $N$ increases from 8 to 32. Increasing $N$ changes array geometry, total TX power, and the number of Stage-II power measurements. With the proposed sparse array, User~2's BER decreases from $3.56\times10^{-3}$ at $N=8$ to $1.15\times10^{-6}$ at $N=32$. At each tested $N<32$, the proposed sparse arrays yield a lower BER for User~2 than all three baseline arrays.
Figures~\ref{fig:sparse_array_results}(b) and~\ref{fig:sparse_array_results}(c) compare BER and angular RMSE for different sparse arrays as ROP at the PD input varies from $-8$ to $+2$~dBm. With the proposed arrays, Users~1 and~2 require ROPs of $-5.57$ and $-4.09$~dBm, respectively, to reach a BER of $7.66\times10^{-2}$. Compared with Periodic, Complementary and GTA, the required ROP is reduced by $0.44$, $0.34$ and $0.39$~dB for User~1 and by $0.43$, $0.40$ and $0.38$~dB for User~2, respectively. 
When ROP is equal to $+2$~dBm, the proposed arrays achieve angular RMSEs of $1.20^\circ$ and $1.68^\circ$ for sensing targets~1 and~2, respectively. Angular ambiguities in the Periodic array result in much larger RMSEs of $48.21^\circ$ and $69.60^\circ$. Compared with Complementary and GTA baselines, the proposed arrays reduce angular RMSE by $19.9$--$35.5\%$ across both targets. Figure~\ref{fig:codebook_results}(d) and (e) compare four different Stage-II codebooks.
At a BER threshold of $7.66\times10^{-2}$, the proposed codebook reduces the required ROP by $2.64$, $4.31$ and $2.75$~dB for User~1 and by $4.19$, $6.09$ and $4.76$~dB for User~2, compared with PN, CDP and CL, respectively. With the proposed codebook, Users~1 and~2 reach a BER of $3.8\times10^{-3}$ at ROPs of $-2.25$ and $-0.44$~dBm, respectively; PN, CDP and CL do not reach this BER threshold even at $+2$~dBm ROP. Moreover, at $+2$~dBm ROP, the proposed codebook reduces angular RMSE by $34.2$--$41.7\%$ across both targets compared with PN, CDP and CL as shown in Fig. \ref{fig:six_results}(e). Figure~\ref{fig:six_results}(f) shows that Target~1 lies beyond the 4.80-m unambiguous range of fixed comb pilots spaced 32 subcarriers apart (Comb32). Staggered-comb pilots~\cite{zhang2024staggered} suppress the false range peak near 1.39~m and retain the true target peak near 6.19~m.

\section{Conclusion}
We demonstrated sparse-array multi-user ISAC over 10-km fiber and a 0.635-m FSO link. At $+2$~dBm ROP, angular RMSEs of $1.20^\circ$ and $1.68^\circ$ were achieved for the two sensing targets. Compared with baselines, the proposed codebook reduced the required ROP by $2.64$--$6.09$~dB for both users at a BER of $7.66\times10^{-2}$. The probing codebook enabled power-based angle estimation without phase alignment between beam measurements while serving both users.

\begingroup
\makeatletter
\renewenvironment{thebibliography}[1]
  {\footnotesize
   \list{[\arabic{enumiv}]}{%
     \settowidth{\labelwidth}{[#1]}%
     \setlength{\labelsep}{0.4em}%
     \setlength{\leftmargin}{\labelwidth}%
     \addtolength{\leftmargin}{\labelsep}%
     \setlength{\itemsep}{0pt}%
     \setlength{\parsep}{0pt}%
     \setlength{\topsep}{0pt}%
     \usecounter{enumiv}%
     \let\p@enumiv\@empty
     \renewcommand{\theenumiv}{\arabic{enumiv}}}%
   \raggedright}
  {\endlist}
\makeatother
\begin{multicols}{2}[\section*{References}]

\end{multicols}
\endgroup

\end{document}